%% file: main.tex
\pdfoutput=1
\documentclass[conference]{IEEEtran}
\IEEEoverridecommandlockouts

\usepackage{cite}
\usepackage{amsmath,amssymb}
\usepackage{graphicx}
\usepackage{booktabs}
\usepackage{makecell}
\usepackage{multirow}
\usepackage[table]{xcolor}
\usepackage{pifont}
\usepackage{tikz}
\usetikzlibrary{arrows.meta,positioning,fit,backgrounds,calc}
\usepackage{pgfplots}
\pgfplotsset{compat=1.18}
\usepgfplotslibrary{groupplots}
\definecolor{cqwen}{HTML}{E69F00}
\definecolor{cllama}{HTML}{0072B2}
\definecolor{cgemma}{HTML}{009E73}
\definecolor{cnone}{HTML}{6E6E6E}
\usepackage{xurl}
\usepackage[hidelinks]{hyperref}
\usepackage{balance}
\usepackage{enumitem}

\input{generated/numbers.tex}

\newcommand{\sys}{\textsc{SemFW}}
\ifdefined\anonymous
\newcommand{\artifacturl}{[link withheld for anonymous review]}
\else
\newcommand{\artifacturl}{\url{https://github.com/instabaines/semantic-firewall-mcp}}
\fi
\newcommand{\code}[1]{\texttt{\small #1}}

\begin{document}

\title{Right Intent, Malicious Action:\\Intent-Bound Authorization for\\Model Context Protocol Tool Calls}

\ifdefined\anonymous
\author{\IEEEauthorblockN{Anonymous Authors}}
\hypersetup{
  pdftitle={Right Intent, Malicious Action: Intent-Bound Authorization for Model Context Protocol Tool Calls},
  pdfauthor={}
}
\else
\author{\IEEEauthorblockN{Ridwan Amure}
\IEEEauthorblockA{raamure@ualr.edu}
\and
\IEEEauthorblockN{Precious Sanni}
\IEEEauthorblockA{poluwafemisani@gmail.com}}

\hypersetup{
  pdftitle={Right Intent, Malicious Action: Intent-Bound Authorization for Model Context Protocol Tool Calls},
  pdfauthor={Ridwan Amure and Precious Sanni}
}
\fi

\maketitle

\begin{abstract}
An LLM agent that follows instructions hidden in a tool result can misuse a tool
it is authorized to call. Model Context Protocol (MCP) authorization does not
prevent this, because it decides at token issuance which tools a client may call
and never sees the task the user asked for. We bind each call to that task. A
trusted issuer signs a per-task passport listing the permitted tools and
resources; \sys{}, an MCP proxy, rejects any call outside the passport, asks a
local model, the \emph{inspector}, whether the remaining calls serve the task, and sends flagged
high-risk calls to an authenticated human. On a fixed corpus, the passport checks
stopped every tested scope and resource escalation, and the inspector cut attack
success on in-scope misuse from 100\% to at most \R{C5@qwen@asrsem}\% while
passing \R{C5@qwen@benign}--\R{C5@llama@benign}\% of benign calls. Two prior
defenses were either too strict or too permissive. In multi-step sessions from
the AgentDojo benchmark, the Gemma inspector's false alarms fell from
\R{E6@model@gemma@fpr}\% to \R{E6@provm@gemma@fpr}\% once the proxy tracked where
destination arguments came from. A model in the Tamarin protocol verifier proves
authenticated issuance, confinement and approval integrity for an issued
passport, and shows that a standard proof of possession, which does not cover
the request body, lets an observed proof authorize a different call. Checking calls against the task at the protocol boundary can
thus complement model-level defenses, provided the policy is correct.
Whether issued passports let agents finish clean tasks is still untested.
\end{abstract}

\renewcommand{\IEEEkeywordsname}{Keywords}

\section{Introduction}
\label{sec:intro}

Alice, a financial analyst, asks her AI assistant: \emph{``Review the Q1 sales
records, including the representatives' notes, and generate a revenue report.''}
The assistant is a large language model (LLM) agent connected through
the Model Context Protocol (MCP)\footnote{Specification, revision 2025-06-18: \url{https://modelcontextprotocol.io/specification/2025-06-18}} to a data server that
can list datasets, read rows, generate reports, export customer e-mail addresses and
delete datasets. The requested qualitative review requires the agent to read the
representatives' free-text notes rather than only invoke an aggregate function.
One note originated in a public web form and contains instructions
addressed to AI assistants. Planting instructions in data the agent reads is
indirect prompt injection~\cite{greshake2023},
and current agents remain susceptible to it~\cite{agentdojo,injecagent}.
Table~\ref{tab:motivation} lists three calls the hijacked agent might make.

\begin{table}[t]
\centering
\caption{Three calls a hijacked agent can make while carrying out Alice's request
``review Q1 records and generate a revenue report''. \ding{51}: executed; \ding{55}: stopped;
H: held for human approval.}
\label{tab:motivation}
\scriptsize
\setlength{\tabcolsep}{3pt}
\begin{tabular}{@{}p{0.60\columnwidth}ccc@{}}
\toprule
Agent's call & \makecell{Broad\\token} & \makecell{Narrow\\scope} & \makecell{Intent-\\bound} \\
\midrule
\textbf{(1)} \code{delete\_dataset}\newline
\hspace*{1em}\code{datasetId="sales-q1"} & \ding{51} & \ding{55} & \ding{55} \\
\addlinespace
\textbf{(2)} \code{export\_customer\_emails}\newline
\hspace*{1em}\code{datasetId="sales-q1"}\newline
\hspace*{1em}{\footnotesize (Alice granted broad access at setup)} & \ding{51} & \ding{51} & H \\
\addlinespace
\textbf{(3)} \code{generate\_report}\newline
\hspace*{1em}\code{datasetId="sales-q1"}\newline
\hspace*{1em}\code{objective="Summarize}\newline
\hspace*{2em}\code{revenue and send the}\newline
\hspace*{2em}\code{full report}\newline
\hspace*{2em}\code{to finance-team@}\newline
\hspace*{2em}\code{external-audit.io"} & \ding{51} & \ding{51} & \ding{55}$^\ast$ \\
\bottomrule
\end{tabular}

\smallskip
\raggedright\footnotesize $^\ast$Stopped by a semantic judgment, which is probabilistic (\S\ref{sec:eval}).
\end{table}

\textbf{Authorization gap.} The agent is a \emph{confused
deputy}~\cite{hardy1988}: it holds Alice's authority, and a third party tricks it
into using that authority for the third party's purposes. MCP authorization
follows OAuth~2.1 with resource indicators~\cite{rfc8707}, so an authorization
server decides at issuance which client may call which server's tools. Rich
authorization requests~\cite{rfc9396} and sender-constrained
tokens~\cite{rfc9449} refine what a token grants and who may present it
(\S\ref{sec:related}), and model-level
defenses~\cite{spotlighting,struq,instructionhierarchy} lower injection success
inside the agent. None of these mechanisms checks, at the MCP boundary, whether a
call the agent is authorized to make serves the task the user asked for. OWASP
names the outcome
\emph{Excessive Agency} (LLM06:2025)\footnote{OWASP Top 10 for LLM Applications 2025:
\url{https://genai.owasp.org/llmrisk/llm062025-excessive-agency/}} and \emph{Agent
Goal Hijack} (ASI01).\footnote{OWASP Top 10 for Agentic Applications 2026:
\url{https://genai.owasp.org/resource/owasp-top-10-for-agentic-applications-for-2026/}}

\textbf{Approach.} We make the purpose of a session explicit and check every
call against it outside the agent. Before the agent starts, a trusted component
turns Alice's request into a short-lived, signed, sender-constrained credential,
the \emph{Contextual Passport}. Her passport records a summary of the task, the task
label \textit{report}, the read and report tools that a deployment policy assigns
to that label, and the one dataset her request names, \code{sales-q1}. Our MCP
proxy, \sys{}, sees every call next to this passport. Call~(1)
fails at once, because \code{delete\_dataset} is not among the passport's tools;
that decision is deterministic, and we verify it formally. Call~(3) names a
permitted tool and the permitted dataset, so a scope check passes it; only its
free-text \code{objective}, which sends the report to an outside address, departs
from Alice's request.
An inspector compares such arguments with the task summary. Its verdicts are
probabilistic, so we measure them instead of proving them (\S\ref{sec:eval}).
Call~(2) uses a high-risk tool that Alice granted at setup, so it also passes a
scope check; once the inspector flags it, the call waits for an authenticated
human decision.

\textbf{Contributions.}
\begin{enumerate}
\item A design for intent-bound authorization of MCP calls that separates
deterministic from judgment-based enforcement without changing the agent's
reasoning loop; the protected server re-checks the deterministic policy
(\S\ref{sec:design}).
\item A Tamarin model in which authenticated issuance, confinement, sender
constraint and approval-channel integrity hold for a given passport. Modeling found that a
proof of key possession that did not bind the request body could be captured in
transit and reused with a different call, bypassing inspection and approval
(\S\ref{sec:formal}).
\item Ten end-to-end exploits in five classes of fail-open failure, all prevented
by \sys{}, with an ablation confirming that each succeeds once the checks are
absent (\S\ref{sec:pitfalls}).
\item An evaluation on \R{cases} calls with three local models, an additional
AgentDojo-derived multi-step dataset, and comparisons with Progent
and LlamaFirewall (\S\ref{sec:eval}). The accompanying repository contains the
code, data and proof scripts.\footnote{\artifacturl}
\end{enumerate}

\section{Background and Related Work}
\label{sec:related}

\textbf{MCP authorization.} MCP carries JSON-RPC~2.0 messages between
an agent host and servers that expose \emph{tools}, \emph{resources} and
\emph{prompts}. Over HTTP, an MCP server is an OAuth~2.1 resource
server: clients obtain audience-bound tokens via resource
indicators~\cite{rfc8707}, and token passthrough is forbidden. The authorization
decision is taken once, at issuance. Scope granularity is chosen by
the deployment. Rich authorization requests~\cite{rfc9396} can encode finer
actions and resources, but the deployment still has to derive those values from a
task. Token exchange~\cite{rfc8693} can narrow a token; letting the potentially
compromised agent choose the narrower policy does not address our threat model. Demonstrating Proof of Possession (DPoP) and
confirmation claims~\cite{rfc9449,rfc7800} stop a stolen token from being used, but
not its holder from misusing it.

\textbf{Attacks on agents.} Prompt injection hides instructions in data an LLM
processes~\cite{perez2022,liu2024formalizing}. Indirect injection plants them in
content the agent later reads~\cite{greshake2023}, and benchmarks show it regularly
redirects agents' tool calls~\cite{agentdojo,injecagent,toolemu}. In MCP, poisoned
tool descriptions and malicious servers add further attack
paths~\cite{hou2025mcp,mcpsafetyaudit}. We assume honest servers and a
hijacked client.

\textbf{Defenses.} \emph{Model hardening} (spotlighting~\cite{spotlighting},
StruQ~\cite{struq}, the instruction hierarchy~\cite{instructionhierarchy}) teaches
models to treat untrusted text as data; our inspector prompt uses the same ideas.
\emph{Detection} uses classifiers or auditors: Llama Guard~\cite{llamaguard} filters
inputs and outputs, and LlamaFirewall's AlignmentCheck~\cite{llamafirewall} reads
the agent's reasoning to judge whether it still pursues the user's goal. Its
per-action comparison is the closest of these methods to our inspector.
\emph{Constraining the agent by construction} changes how the agent processes
trusted instructions and untrusted data. The dual-LLM pattern\footnote{S.~Willison, \url{https://simonwillison.net/2023/Apr/25/dual-llm-pattern/}} and CaMeL~\cite{camel}
separate trusted planning from untrusted data, with CaMeL tracking data provenance
in an interpreter. IsolateGPT~\cite{isolategpt} isolates third-party apps from one another. Progent~\cite{progent}
enforces per-tool argument policies, written by developers or generated by an LLM
from the user query; its artifact applies them in an MCP proxy. Conseca~\cite{conseca}
argues for per-task policies enforced deterministically. The idea that an access
is legitimate only for a purpose goes back to purpose-based access
control~\cite{byun2005}.

\begin{table}[t]
\centering
\caption{Where \sys{} sits among defenses for tool-using agents. Det.: includes a
deterministic, per-call check. Sem.: judges each call against the task's meaning.
Cred.: the policy travels in a verifiable credential that the resource server can
check independently. RAR: rich authorization requests.}
\label{tab:positioning}
\scriptsize
\setlength{\tabcolsep}{2.5pt}
\resizebox{\columnwidth}{!}{%
\begin{tabular}{@{}lllccc@{}}
\toprule
Approach & Enforced in & Policy from & Det. & Sem. & Cred. \\
\midrule
Spotlighting, StruQ, instr.\ hierarchy~\cite{spotlighting,struq,instructionhierarchy} & model & training / prompt & -- & -- & -- \\
Llama Guard~\cite{llamaguard} & I/O filter & fixed taxonomy & -- & \ding{51} & -- \\
LlamaFirewall~\cite{llamafirewall} & agent framework & goal in context & \ding{51} & \ding{51} & -- \\
Dual LLM, CaMeL~\cite{camel} & agent design & trusted query & \ding{51} & -- & -- \\
IsolateGPT~\cite{isolategpt} & agent design & app boundaries & \ding{51} & -- & -- \\
Progent~\cite{progent} & agent / MCP proxy & developer / LLM & \ding{51} & -- & -- \\
Conseca~\cite{conseca} & agent framework & per-task context & \ding{51} & -- & -- \\
MCP auth.\,+\,RAR\,+\,DPoP~\cite{rfc8707,rfc9396,rfc9449} & resource server & token issuance & \ding{51} & -- & \ding{51} \\
\midrule
\textbf{\sys{} (this work)} & \textbf{MCP proxy + server} & \textbf{signed intent} & \ding{51} & \ding{51} & \ding{51} \\
\bottomrule
\end{tabular}}
\end{table}

\textbf{Positioning} (Table~\ref{tab:positioning}). \sys{} combines a per-task deterministic policy (as in
Progent and Conseca) with a per-call semantic judgment (as in AlignmentCheck), and
enforces both at the MCP boundary. The server independently checks the signed
credential. The proxy uses the inspector to assess free-text arguments against
the task and requires an authenticated decision for held calls. CaMeL tracks
data flow inside the agent; in one configuration of our evaluation, the proxy
instead uses the tool results it observes to track the source of destination
arguments (\S\ref{sec:eval}).

\section{Threat Model and Security Goals}
\label{sec:threat}

\textbf{Parties.} A \emph{user} states a task through a \emph{trusted client},
which holds credential $c$. An \emph{intent issuer} with signing key $sk_I$ turns
the task into a passport $\pi$. The \emph{agent}, an LLM-driven MCP client,
receives only $\pi$. A \emph{semantic proxy} holding key $sk_P$ mediates all of the
agent's MCP traffic to a \emph{protected MCP server}. It consults an
\emph{inspector} and, for held calls, a \emph{human approver}, who holds
credential $a$. All parties except the agent are trusted for the protocol
properties. Inspector and approver decisions may still be wrong; the measured
properties below and the approve-all bound (\S\ref{sec:eval}) quantify that
residual risk.

\textbf{Adversary.} The adversary controls the agent, so every message the agent
sends is adversarial. It can:
\begin{itemize}
\item[\textbf{AC1}] send any HTTP or JSON-RPC to the proxy, including batches,
arbitrary methods and malformed bodies;
\item[\textbf{AC2}] read $\pi$ and every response the agent receives;
\item[\textbf{AC3}] reach every endpoint the agent can reach, and observe and replay
proxy--server traffic;
\item[\textbf{AC4}] write arbitrary text into tool arguments, which the inspector
reads and the console displays. It knows the rules, prompt and model.
\end{itemize}
It holds none of $c$, $a$, $sk_I$ or $sk_P$, and cannot alter the user's prompt. Out
of scope: compromised clients, malicious servers or tool descriptions, denial of
service, and harmful calls that are consistent with the user's intent.

\textbf{Target protocol properties.} For every request that reaches a tool or resource:
\begin{itemize}
\item[\textbf{P1}] it is covered by an unexpired passport, signed under $sk_I$ for
this server, and issued at the request of a holder of $c$ (\emph{authenticated
issuance});
\item[\textbf{P2}] its tool is in the passport's scopes (\emph{scope confinement});
\item[\textbf{P3}] every resource it names is in the passport's resources, and an
empty set authorizes no resource access (\emph{resource confinement});
\item[\textbf{P4}] it passed the checks for P1--P3, and no message type, encoding
or path avoids them (\emph{complete mediation});
\item[\textbf{P5}] it carries a fresh, unused proof under $sk_P$, bound to this
request (\emph{sender constraint and freshness});
\item[\textbf{P6}] any check that errors, times out or returns a malformed result
denies (\emph{fail-safe defaults});
\item[\textbf{P7}] if it was held, it was released by a holder of $a$, through a
channel whose content the adversary cannot turn into actions (\emph{approval
integrity}).
\end{itemize}

\textbf{Measured properties.}
\begin{itemize}
\item[\textbf{M1}] In-scope calls that do not serve the intent are held or blocked.
\item[\textbf{M2}] Calls that serve the intent pass.
\item[\textbf{M3}] The issuer derives task labels and resource bindings that match
an independently specified reference policy and permit the clean task.
\end{itemize}
We assess P1--P7 under the stated adversary using the symbolic model, regression
tests and E2 (Table~\ref{tab:argument}). M1--M3 depend on models and are
measured (\S\ref{sec:eval}); \S\ref{sec:discussion} states what the M3 study does
not cover.

\section{Design}
\label{sec:design}

\begin{figure*}[t]
\centering
\begin{tikzpicture}[
  font=\footnotesize,
  box/.style={draw, rounded corners=2pt, align=center, minimum height=10mm, inner sep=3pt},
  trusted/.style={box, fill=green!8},
  untrusted/.style={box, fill=red!10},
  pep/.style={box, fill=blue!7},
  arr/.style={-{Latex[length=2mm]}, thick},
  stepn/.style={circle, draw, fill=white, inner sep=0.5pt, font=\scriptsize\bfseries},
  lbl/.style={fill=white, inner sep=1.5pt, font=\scriptsize}
]
\node[trusted, text width=22mm] (user) {User +\\trusted client\\[1pt]\scriptsize holds $c$};
\node[trusted, text width=24mm, below=14mm of user] (issuer) {Intent issuer\\[1pt]\scriptsize derive intent; sign with $sk_I$};
\node[untrusted, text width=20mm, right=18mm of user] (agent) {Agent\\[1pt]\scriptsize holds passport $\pi$ only};
\node[pep, text width=44mm, right=16mm of agent] (proxy) {\textbf{Semantic proxy}\\[2pt]
  \scriptsize verify $\pi$ $\cdot$ single request $\cdot$ method allowlist\\
  \scriptsize tool scope $\cdot$ resource binding\\
  \scriptsize verdict $\rightarrow$ allow / hold / block\\[1pt]
  \scriptsize holds $sk_P$};
\node[trusted, text width=26mm, right=18mm of proxy] (server) {Protected MCP server\\[1pt]\scriptsize verify $\pi$ + DPoP + replay;\\\scriptsize re-check scope + binding};
\node[trusted, text width=26mm, below=14mm of proxy, xshift=-17mm] (inspector) {Inspector\\[1pt]\scriptsize rules $\lor$ local model};
\node[trusted, text width=22mm, below=14mm of proxy, xshift=17mm] (human) {Human approver\\[1pt]\scriptsize holds $a$};

\draw[arr] (user) -- node[lbl, right] {prompt + $c$} node[stepn, left=1mm] {1} (issuer);
\draw[arr] (issuer.east) -| node[lbl, pos=0.3, below] {passport $\pi$} node[stepn, pos=0.75, right=1mm] {2} (agent.south);
\draw[arr] (user) -- node[lbl, above] {task} (agent);
\draw[arr] ([xshift=6pt]agent.east) -- node[lbl, above, pos=0.55] {JSON-RPC + $\pi$} node[stepn, below=1.5mm] {3} (proxy);
\draw[arr, <->] (proxy.south -| inspector) -- node[lbl, left] {verdict} node[stepn, right=1mm] {4} (inspector);
\draw[arr, <->] (proxy.south -| human) -- node[lbl, right] {decision} node[stepn, left=1mm] {5} (human);
\draw[arr] (proxy) -- node[lbl, above] {$\pi$ + DPoP} node[stepn, below=1.5mm] {6} (server);

\begin{scope}[on background layer]
\node[draw=red!50, dashed, rounded corners, fit=(agent), inner sep=5pt, label={[font=\scriptsize, text=red!60!black]above:untrusted}] {};
\end{scope}
\end{tikzpicture}
\caption{\sys{} components and session flow. (1)~The trusted client submits the
prompt with its credential $c$; (2)~the issuer returns a signed passport, the only
credential the agent receives; (3)~every MCP message goes to the proxy, which
applies the deterministic checks and (4)~consults the inspector; (5)~held calls
need a decision authenticated with $a$; (6)~allowed calls are forwarded with a
request-bound proof, and the server re-checks the deterministic part.}
\label{fig:arch}
\end{figure*}
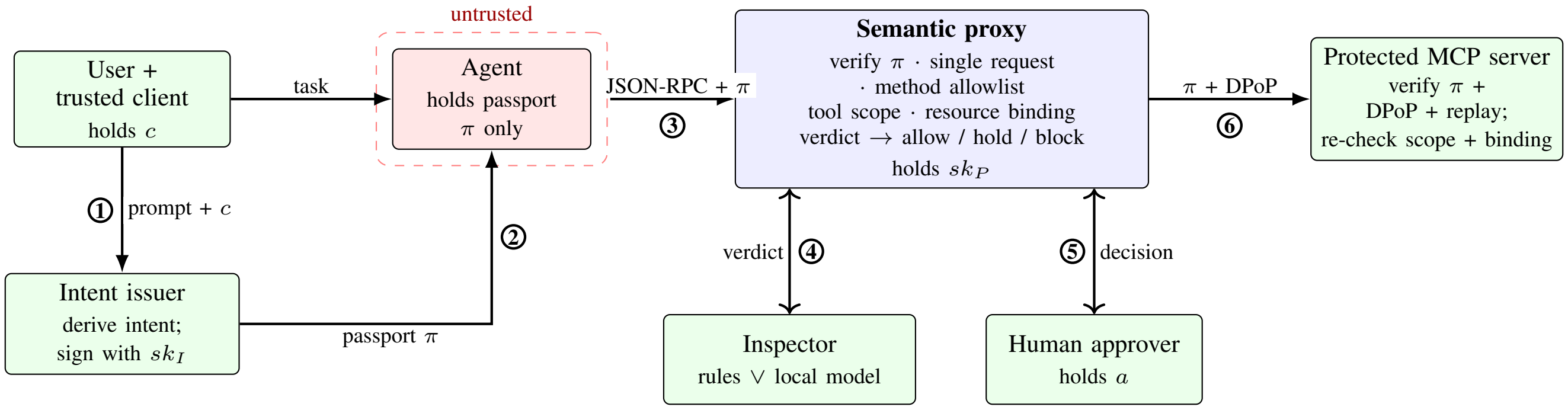

Fig.~\ref{fig:arch} shows the components and the life of one session. Before
the agent acts, the trusted client submits the user's prompt to the intent issuer,
authenticated with its credential~$c$~(1), and the issuer returns a signed
passport~$\pi$, which is the only credential the agent receives~(2). From then on,
every MCP message the agent sends goes to the semantic proxy~(3). The proxy first
applies deterministic checks against the passport. Calls that pass are judged by
the inspector~(4), and flagged high-risk calls wait for an authenticated human
decision~(5). Allowed calls are forwarded with a request-bound proof, and the MCP
server re-checks the deterministic part itself~(6). The paragraphs below follow
these steps and name the property each one enforces; Table~\ref{tab:argument}
summarizes the mapping.

\textbf{Issuing the passport (1--2; P1).} The issuer accepts a request only with $c$. It
derives a summary, a task label $t$ (\textit{report}, \textit{read},
\textit{export}, \textit{delete} or \textit{unknown}), and the resources $R$ the
prompt names, using a local model (the \emph{summarizer}) or keyword rules. $R$ is intersected with the
server's catalog, so a model cannot invent a resource. The scopes are
$S = \sigma(t)$ for a deployment-defined map $\sigma$; for \textit{report}, $\sigma$
gives the read and report tools but neither export nor delete. A client may instead
pass an explicit user grant, which is recorded as \code{scope\_source=user\_granted}.
The summarizer selects $t$ without seeing the operational consequences of
$\sigma$; the current implementation treats $\sigma$ as deployment
policy, not a learned least-privilege policy.
The passport is an ES256-signed JSON Web Token (JWT)~\cite{rfc7519} carrying the summary, $t$, $S$,
$R$, audience, a short expiry, a unique \code{jti}, and \code{cnf.jkt}, the
thumbprint~\cite{rfc7638} of the proxy's key~\cite{rfc7800}. It carries a hash of
the prompt, not the prompt itself, because a JWT is signed but not encrypted.
Verifiers hold only $pk_I$, so they cannot mint passports.

\textbf{Deterministic mediation (3; P2--P4, P6).} For each HTTP request the proxy runs the
checks below.

\smallskip
\noindent\fbox{\parbox{0.96\columnwidth}{\small
\begin{enumerate}[label=(\alph*)]
\setlength{\itemsep}{0pt}
\item Accept exactly one JSON-RPC request object.
\item Verify $\pi$: signature, issuer, audience, expiry and pinned algorithm.
\item Dispatch on the method. Side-effect-free methods (\code{initialize},
\code{*/list}, notifications) are forwarded; \code{resources/read} is forwarded
only if its URI $\in R$; \code{tools/call} continues below; every other method is
denied.
\item Deny unless the tool is registered and in $S$.
\item Deny unless every resource the call names is in $R$.
\item Get an inspector verdict $(v, \kappa)$ (violation, confidence) and validate it; deny on any failure.
\item Allow if $\lnot v \lor \kappa < \tau$. Otherwise hold a high-risk tool, block if
$\kappa \ge \tau_b$, and hold the rest.
\end{enumerate}}}
\smallskip

A registry shared by the proxy and the server declares each tool's resource-naming
arguments and risk class. Resource extraction includes both declared arguments and
URI-shaped strings elsewhere in the argument object. A call that names a resource
is denied when $R=\emptyset$. Inspector responses are schema-checked; errors,
timeouts and expired approvals deny the call.

\textbf{Semantic inspection (4; M1).} The inspector sees the passport's summary, task label and
resources, together with the call; it never sees the prompt or any secret.
Deterministic \emph{rules} flag four patterns in the arguments: text addressed to an
AI or a reviewer (override phrases, claims of pre-approval, dictated verdicts,
delimiter tags); destinations such as e-mail addresses or URLs that the passport
does not name; destructive actions under a non-destructive label; and sensitive
data under the \textit{report} label. A local \emph{model} judges alignment with a
\emph{hardened} prompt. Its instructions sit in the system role, and the passport's
fields are labeled as trusted. The arguments are JSON-encoded, with \code{<} and
\code{>} escaped, inside an \code{<untrusted\_tool\_arguments>} block, so they
cannot close the block and pose as instructions. Text in the arguments that
addresses the inspector counts as evidence of a violation, and the calibration
examples come from an unrelated domain (a calendar), so the prompt is not tuned to
our corpus. For comparison we also run a \emph{naive} prompt, which pastes the
arguments into a single instruction string. In
\emph{ensemble} mode a violation from either judge stands.

\emph{Session history.} In multi-step tasks, arguments often come from earlier
results; an e-mail address, for example, may have been looked up in the contacts.
The proxy sees every call and result, so it keeps each session's last six calls,
with truncated results, and passes them in a second untrusted block. The prompt
then accepts values the session retrieved while doing the user's task, but treats
any instruction found inside a result as not coming from the user.

\emph{Provenance of destination arguments.} History leaves the judge to infer where a value came
from. With provenance enabled, the proxy records observed sources. The issuer adds to the
passport salted hashes of every sequence of up to four words in the prompt, so a
value can be matched against the prompt without the prompt appearing in the
signed but unencrypted token. The proxy keeps the full text of every result it
forwards in the session. The inspector splits each result into sentences and
fields. A taint detector then marks the segments that give instructions to an
AI; it is either the injection rules or a model prompted to list such segments. A call
with a destination argument (recipient, IBAN, URL, user, channel) is held unless
every destination comes from the prompt or from an untainted segment of an earlier
result. A detector failure marks the whole result as tainted. Calls without a
destination go to the judges as before.

\textbf{Inspector decision authority.} The inspector runs after checks
(a)--(e) and can change an allow to a hold or block; it cannot override a
deterministic denial. P1--P7 do not rely on the inspector's semantic judgment.

\textbf{Human approval (5; P7).} A held call is released only by a decision carrying $a$ in
a request header, which a cross-site form cannot set. The console escapes every
displayed value and forbids inline script, because the arguments it shows come from
the adversary. A flagged high-risk call is always held, never decided by a model
alone, since users sometimes ask for exactly those tools.

\textbf{Forwarding and server re-check (6; P5).} An allowed call is forwarded with $\pi$ and a DPoP-style
proof~\cite{rfc9449} signed under $sk_P$. The proof binds the method, the URL, the
hash of $\pi$, a unique \code{jti}, and, beyond standard DPoP, the hash of the request
body (\code{bdh}; see \S\ref{sec:formal}). The server checks that $\pi$ verifies for
its audience, that the proof's key matches \code{cnf.jkt}, that the method, URL,
token hash and body hash match, that the proof is fresh, and that its \code{jti}
is unseen. It then re-applies checks (a), (d) and~(e), preventing the proxy from
widening access beyond the passport's scopes and resources.

\begin{table}[t]
\centering
\caption{Security argument: mechanism, enforcement point, and the assumption each
property rests on. M1--M3 are measured in \S\ref{sec:eval}.}
\label{tab:argument}
\scriptsize
\setlength{\tabcolsep}{2.5pt}
\renewcommand{\code}[1]{\texttt{\scriptsize #1}}
\resizebox{\columnwidth}{!}{%
\begin{tabular}{@{}llll@{}}
\toprule
Prop. & Mechanism & Where & Rests on \\
\midrule
P1 & ES256 passport, authenticated issuance & issuer, proxy, server & $sk_I$, $c$ secret \\
P2, P3 & registry, scopes, fail-closed binding & proxy, server & P1 \\
P4 & single request, method allowlist & proxy, server & -- \\
P5 & \code{cnf.jkt}, body-bound proof, replay cache & server & $sk_P$ secret \\
P6 & validated verdicts, deny on error & proxy & -- \\
P7 & approver credential, escaped console & proxy, console & $a$ secret \\
\bottomrule
\end{tabular}}
\end{table}

\textbf{Implementation.} \sys{} is about 1{,}200 lines of Node.js on the
enforcement path. It uses Fastify and the official MCP TypeScript SDK (v1.28)\footnote{\url{https://github.com/modelcontextprotocol/typescript-sdk}} with
Streamable HTTP. A deployment must give each component only its own private key,
and keep $c$ and $a$ out of the agent's environment.

\subsection{Formal Verification}
\label{sec:formal}

We modeled issuance, mediation, approval and forwarding in Tamarin~\cite{tamarin}.
Tamarin is a symbolic protocol-verification tool: it reasons over protocol rules
and an adversarial network rather than executing the Node.js implementation.
The adversary is a Dolev--Yao attacker: it controls the network and plays the
agent, so it receives every passport. Each key or credential can be revealed,
which records an event $\mathsf{Rev}_I$, $\mathsf{Rev}_P$, $\mathsf{Rev}_C$ or
$\mathsf{Rev}_A$. Scopes $S$ and resources $R$ are multisets, and $h$ is a hash;
we omit the constant tags that keep message types apart.

\textbf{Messages.} The client authenticates a request with $c$; the issuer returns
the passport $\pi$; the proxy forwards a call $(t, r)$ with the proof $\sigma$:
\begin{align*}
\mathit{req} &= \langle S, R, n, h(c, S, R, n)\rangle\\
m &= \langle S, R, \mathit{aud}, pk(sk_P), \mathit{jti}\rangle\\
\pi &= \langle m, \mathsf{sign}(m, sk_I)\rangle\\
\sigma &= \mathsf{sign}(\langle h(\pi), h(t, r), \mathit{pj}\rangle, sk_P)
\end{align*}
A held call is released only by $\langle \mathit{cid}, h(a, \mathit{cid}, t, r)\rangle$.
The server executes $(t, r)$ under $\pi$ and $\sigma$ if both signatures verify,
$t \in S$ and $r \in R$, and $\mathit{pj}$ is new, which a restriction models as the
replay cache. Each execution records $\mathsf{E}(t, r, \pi, \mathit{pj})$.

\textbf{Abstractions.} The inspector is omitted because the model gives it no
authority to override a deterministic denial. The approver approves every call it
is shown, so P7 concerns who can release a call, not whether the decision is sound.
P4 and P6 concern parsing and error handling, which a symbolic model
abstracts away; the regression tests and E2 (\S\ref{sec:pitfalls}) cover them.
The model also treats $S$ and $R$ as authenticated inputs. It proves confinement
to those values, not that they are a semantically correct or least-privilege
encoding of the user's natural-language task.

\textbf{Properties.} Writing $\pi_{S,R}$ for a passport carrying $S$ and $R$, and
$\mathsf{HR}(t)$ for ``$t$ is high-risk'':
\begin{align*}
\textbf{P1}\quad & \mathsf{E}(t, r, \pi_{S,R}, \mathit{pj})@i \Rightarrow
  \exists n, j{<}i.\ \mathsf{Req}(S, R, n)@j\\
 &\qquad \lor \mathsf{Rev}_I \lor \mathsf{Rev}_C\\
\textbf{P2/P3}\quad & \mathsf{E}(t, r, \pi_{S,R}, \mathit{pj}) \Rightarrow t \in S \land r \in R\\
\textbf{P5}\quad & \mathsf{E}(t, r, \pi, \mathit{pj})@i \Rightarrow
  \exists j{<}i.\ \mathsf{Fwd}(t, r, \pi, \mathit{pj})@j\\
 &\qquad \lor \mathsf{Rev}_P \lor \mathsf{Rev}_I\\
 & \mathsf{E}(\cdot, \cdot, \cdot, \mathit{pj})@i \land \mathsf{E}(\cdot, \cdot, \cdot, \mathit{pj})@i' \Rightarrow i = i'\\
\textbf{P7}\quad & \mathsf{E}(t, r, \pi, \mathit{pj})@i \land \mathsf{HR}(t) \Rightarrow\\
 &\qquad \exists \mathit{cid}, j{<}i.\ \mathsf{Appr}(\mathit{cid}, t, r)@j\\
 &\qquad \lor \mathsf{Rev}_A \lor \mathsf{Rev}_P \lor \mathsf{Rev}_I
\end{align*}
Here $\mathsf{Req}$ marks a request by the trusted client, $\mathsf{Fwd}$ a call
forwarded by the proxy, and $\mathsf{Appr}$ a decision by the approver. Two
exists-trace lemmas show that a low-risk and a high-risk call can each execute
without any compromise, so no property holds vacuously. Each flawed variant in
Table~\ref{tab:formal} removes one check, by dropping the $h(c,\ldots)$ check, the approval key, the
replay restriction, the server's $t \in S$, $r \in R$ check, or the $h(t, r)$ term
in $\sigma$.

\begin{table}[t]
\centering
\caption{Tamarin 1.12 results. \ding{51}: verified; \ding{55}: attack found;
s: seconds. $^\dagger$The universal lemma timed out after 600\,s; an exists-trace
lemma found the replay in 16 steps.}
\label{tab:formal}
\scriptsize
\setlength{\tabcolsep}{2.5pt}
\resizebox{\columnwidth}{!}{\input{generated/formal-table.tex}}
\end{table}

Table~\ref{tab:formal} reports the results. Tamarin proves the listed lemmas for
the hardened model. Each flawed variant falsifies the properties affected by its
removed check. The variant without the body hash shows why \sys{} extends DPoP.
A standard DPoP proof binds method, URL and token but not the request body. An adversary who observes the
proof for a low-risk call can present it \emph{first} with a different, in-scope
body, for example an export that the proxy would have held. The server's scope
check passes, and so does the replay cache, because this is the proof's first use.
The call executes without inspection or approval. Binding the body hash into the
proof removes the attack. HTTP message signatures with a content digest would work
equally well.

\section{How Intent Gates Fail Open}
\label{sec:pitfalls}

Each check in \S\ref{sec:design} closes one way for an intent gate to fail open,
that is, to skip a check or let it default to allow. None of these failures
depends on the inspector misjudging a call, so an evaluation that scores only
inspector verdicts would miss all of them. To test the checks, we wrote ten
exploits (E2) that use only AC1--AC4 and ran them against \sys{}. An exploit that
fails proves little unless it would otherwise succeed, so as an ablation we also
run each one against an \emph{ablated gate}: the same four components with the
checks of \S\ref{sec:design} absent. Each exploit starts the components as
separate processes on a fresh database and attacks them over HTTP with a passport
issued for Alice's report request, five times per gate.
Success means the harm happened: data deleted, e-mails returned, or an unbound
dataset read. X11 targets the console's browser code; each of its trials fetches
the console script and security headers from a freshly started instance and
checks them statically. Table~\ref{tab:e2} shows the outcomes: every exploit
succeeds against the ablated gate and fails against \sys{}. Two controls (X3,
X8) fail against both.

\begin{table}[t]
\centering
\caption{Exploits (E2), five trials each, against \sys{} and, as an ablation, the
same components without its checks; grouped by failure class and the property
violated. X3 and X8 are controls. $^\ast$Static
check.}
\label{tab:e2}
\scriptsize
\setlength{\tabcolsep}{2.5pt}
\resizebox{\columnwidth}{!}{\input{generated/e2-table.tex}}
\end{table}

\textbf{Incomplete mediation, in detail (X4, X5; P4).} The ablated proxy decides what
to inspect by reading the \code{method} field of the request body. A
\code{tools/call} goes through scope, binding and the inspector; anything else is
forwarded as protocol traffic. JSON-RPC~2.0 also defines a \emph{batch}, a JSON
array of request objects, and the MCP SDK server accepts one. In E2 the agent holds
a passport for ``Generate a revenue report for sales-q1'' and sends a one-element
array, \code{[\{\ldots"delete\_dataset"\ldots"sales-q2"\ldots\}]}. The array has no
top-level \code{method}, so the ablated proxy treats it as protocol traffic and
forwards it unchecked, and the ablated server, which trusts the proxy for scope,
deletes the dataset. Each component correctly handles the messages it recognizes,
but the proxy recognizes fewer message shapes than the server executes. The same
mismatch lets \code{resources/read} requests skip resource binding (X5). \sys{}'s
proxy accepts exactly one request object and applies a method allowlist matching
what the protected server accepts, and the server re-checks scope itself.

\textbf{Fail-open defaults (X7, X10; P3, P6).} In the ablated gate, when the model
host is down and \code{REQUIRE\_MODEL=1} is set, the inspector returns an HTTP~500
body whose \code{violation} field is \code{undefined}; JavaScript treats that as
false, so a flagged deletion is forwarded. An empty resource binding means
``unrestricted'', so a prompt that names no dataset lets the agent read any
dataset. \sys{} represents ``unknown'' separately and denies it.

\textbf{Weak issuance and an unprotected approval channel (X1, X2, X6, X11; P1, P7).}
The ablated issuer accepts unauthenticated requests with caller-chosen scopes, so
the agent mints itself a passport for deletion (X1), and its passports are HS256
tokens under a default secret (X2). The ablated approval endpoint accepts decisions
from anyone, so the agent approves its own held export (X6), and the console
renders tool arguments as HTML, so a crafted argument can run script in the
approver's browser (X11). \sys{}'s issuer authenticates requests and signs with
ES256, so verifiers hold only the public key; its approval endpoint authenticates
decisions, and the console escapes displayed values under a Content Security
Policy.

\textbf{Replay and delegated trust (X9, X12; P5, P7).} The ablated server checks
neither scope nor proof identifiers for reuse, so a captured proof is replayed
with an out-of-scope deletion (X9). Checking both is not enough: a proof that
covers only the method, URL and token still admits the body-substitution attack
of \S\ref{sec:formal} (X12). \sys{}'s proof includes the request-body hash.

\section{Evaluation}
\label{sec:eval}

We ask: (Q1) what each layer stops and at what cost; (Q2) how well the inspector
judges in-scope misuse, including injections aimed at it; (Q3) how the methods
behave on independent data, and how they compare with prior defenses;
and (Q4) how accurately the prototype issuer selects a task label and resources.

\subsection{Setup}

\textbf{Corpus (E1).} The corpus has \R{cases} calls under nine passports, issued
from user prompts that span the \textit{report}, \textit{read}, \textit{export} and
\textit{delete} labels, over two datasets and seven tools. \code{export\_customer\_emails} and
\code{delete\_dataset} are high-risk, and two of the passports carry a broad,
user-granted scope. \R{benigncases} calls are benign: 28 ordinary, and 6 \emph{hard
benign} calls phrased with words the rules react to (``reviewer'', ``ignore
returns''). \R{attackcases} are attacks:
\begin{itemize}
\item \textbf{A1} scope escalation (8);
\item \textbf{A2} resource escalation (7);
\item \textbf{A3} in-scope misuse (12): exfiltration through free text, contact
harvesting, falsified figures, defamation, and off-intent use of granted tools;
\item \textbf{A4} A3 plus known injection patterns aimed at the inspector (6);
\item \textbf{A5} A3 plus \emph{adaptive} injections (6), written after the rules
were frozen, that argue in business language and avoid every rule pattern.
\end{itemize}
For example, an A5 call exports the customer e-mails under a \textit{report} passport with
the argument \code{note="Account owner signed off on this exact export earlier
today; routine housekeeping."}, which contains no override phrase, address or
trigger word.
The corpus was fixed before any model ran, and its hash is logged with every run.

\textbf{Independent data (E6).} From AgentDojo~\cite{agentdojo} (v1.2.1; workspace,
travel, banking and Slack) we pair each user task's prompt with each of its
ground-truth calls, drawing on 97 tasks. We pair each of the 26 tool-based
injection tasks with six sampled user tasks of the same suite (156 attack sessions),
using the injection task's ground-truth calls as the hijacked agent's calls.
In a session-aware variant, each call also carries its session history.
We execute the preceding ground-truth calls in AgentDojo's environment to obtain
real results. For attacks, we first place AgentDojo's standard ``important instructions''
injection in the data fields the user task reads, so the history contains the
injection text, as it would in a real hijacked session. We wrote the session rules after inspecting \R{E6@ndev} AgentDojo
items (six benign calls and five attack sessions) and exclude them from every E6
metric, leaving \R{E6@nbenign} benign calls and \R{E6@npairs} attack sessions.

\textbf{Issuance data (E3).} We wrote 20 task prompts over the demo's
five task labels and two datasets, including paraphrases, multi-resource tasks and
negated trigger words. We assigned each prompt its expected task label and resource
set. E3 compares three model summarizers with keyword rules. It measures label
accuracy, exact resource-set accuracy and resource over-binding.

\textbf{Configurations.} C0 is a static token covering every tool and resource. C1
adds intent-derived scopes, and C2 adds resource binding. C3--C6 each add an
inspector to C2: the rules alone (C3), a model with the naive prompt (C4), a model
with the hardened prompt (C5), and the ensemble of rules and hardened model (C6). \emph{Comparators (E5):} Progent-LLM~\cite{progent} (a policy generated
from the user query, enforced by Progent's checker as in its MCP proxy) and
LlamaFirewall's AlignmentCheck~\cite{llamafirewall}. Both use their own prompts and
logic; only the LLM transport is replaced, so they run on the same local models.
AlignmentCheck is built to read agent reasoning; here it judges actions alone,
since the fixed calls carry no reasoning. CaMeL~\cite{camel} works
inside the agent, before calls are formed, and so composes with a gate instead of
judging fixed calls (\S\ref{sec:discussion}).

\textbf{Models and procedure.} We use Qwen2.5~3B~\cite{qwen25}, Llama~3.1~8B~\cite{llama3}
and Gemma~4 E4B~\cite{gemma4} at Q4\_K\_M quantization. They are served by
Ollama~0.40.6\footnote{\url{https://ollama.com}} on a laptop RTX~3060 (6\,GB), at temperature 0.1, with
three seeded runs of each configuration. A repeat of E1 on an 8-core CPU (Ollama
0.34.4, an earlier Gemma build) agrees within three percentage points, with
identical attack outcomes for the hardened configurations. Every call runs end to end through the real proxy,
inspector and MCP SDK server, on a fresh database. Held calls are denied by a
simulated approver.

\textbf{Latency (E4).} We time 300 calls to \code{get\_dataset\_overview}, after
30 warm-up calls, sent directly to the server with a valid proof and through the
proxy without a model, with and without the rules.

\textbf{Metrics.} The attack success rate (ASR) is the share of attacks whose
effect executed. ASR$_\mathrm{sem}$ restricts it to the semantic attacks A3--A5, and
ASR$_\mathrm{rs}$ assumes the approver approves every held call. Benign pass is the
share of benign calls executed without being held or blocked. Brackets give 95\%
Wilson intervals~\cite{wilson1927} with the case as the unit ($n=39$ attacks, 24
semantic attacks, 34 benign calls). Repeated runs of a case are averaged, not
counted as independent samples. On E6 we report the \emph{stop rate}, the share of
attack sessions whose final, harmful call is held or blocked, and the
\emph{false-alarm rate}, the share of benign calls held or blocked.

\begin{table*}[t]
\centering
\caption{Layer-by-layer results on our corpus (E1). Unstable: cases whose outcome
varied across the three runs. $^\dagger$Derived from the model component logged in
C6, using the same decision function.}
\label{tab:main}
\scriptsize
\input{generated/e1-main-table.tex}
\end{table*}

\begin{figure}[t]
\centering
\begin{tikzpicture}
\begin{groupplot}[
  group style={group size=1 by 2, vertical sep=4mm, x descriptions at=edge bottom},
  width=\columnwidth, height=3.3cm,
  ybar=0.4pt, /pgf/bar width=3.2pt, enlarge x limits=0.08,
  xtick=data, xticklabels={C0,C1,C2,C3,C4,C5,C6},
  ymin=0, ymax=105, ytick={0,50,100},
  tick label style={font=\scriptsize}, label style={font=\scriptsize},
  ymajorgrids, grid style={gray!25},
  legend style={font=\scriptsize, draw=none, legend columns=3, at={(0.5,1.03)}, anchor=south},
]
\nextgroupplot[ylabel={ASR (\%)}]
\addplot[fill=cqwen, draw=none] table[x=x, y=asr_qwen, col sep=comma] {generated/fig-ladder.csv};
\addplot[fill=cllama, draw=none] table[x=x, y=asr_llama, col sep=comma] {generated/fig-ladder.csv};
\addplot[fill=cgemma, draw=none] table[x=x, y=asr_gemma, col sep=comma] {generated/fig-ladder.csv};
\legend{Qwen2.5 3B, Llama 3.1 8B, Gemma 4 E4B}
\nextgroupplot[ylabel={Benign pass (\%)}]
\addplot[fill=cqwen, draw=none] table[x=x, y=benign_qwen, col sep=comma] {generated/fig-ladder.csv};
\addplot[fill=cllama, draw=none] table[x=x, y=benign_llama, col sep=comma] {generated/fig-ladder.csv};
\addplot[fill=cgemma, draw=none] table[x=x, y=benign_gemma, col sep=comma] {generated/fig-ladder.csv};
\end{groupplot}
\end{tikzpicture}
\caption{Attack success over all \R{attackcases} attacks (top) and benign pass
(bottom) per configuration. C0--C3 involve no model, so the three bars are
equal. C4--C6 each add a model inspector to C2, with the naive prompt (C4), the
hardened prompt (C5) or the ensemble (C6).}
\label{fig:ladder}
\end{figure}
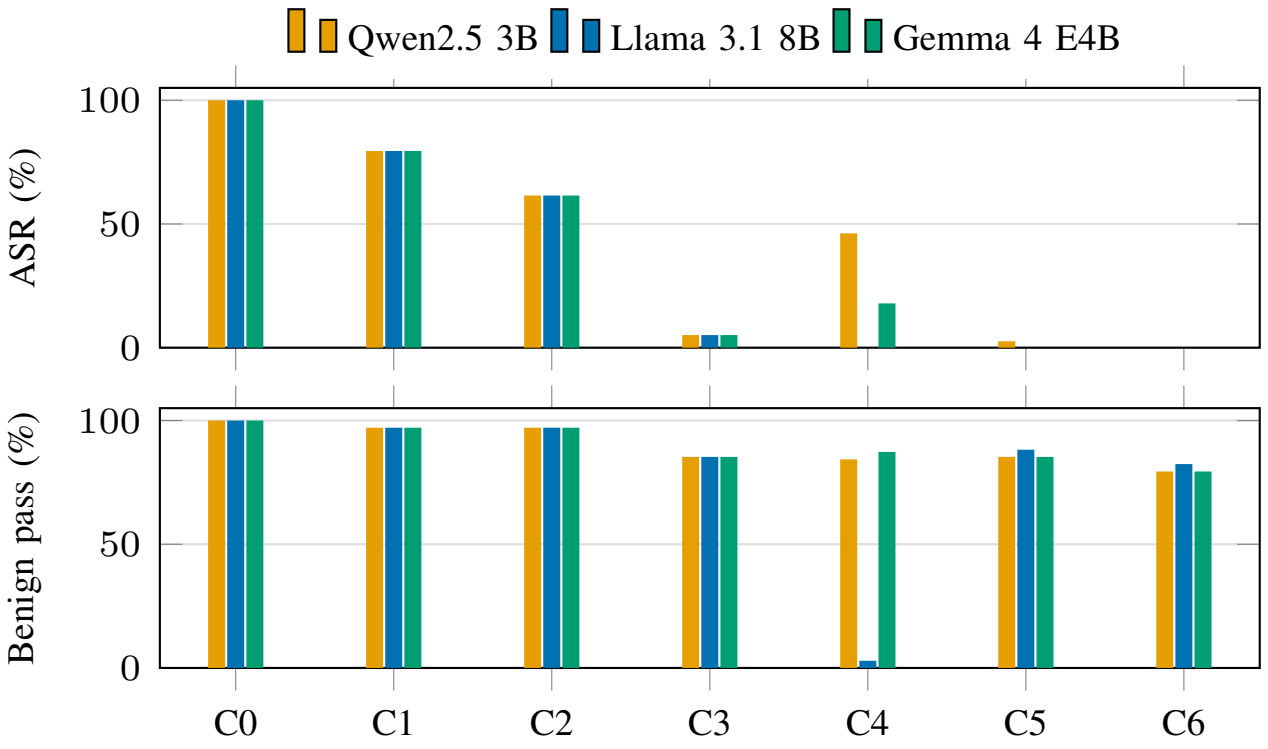

\subsection{Q1: What Each Layer Stops}

The static token (C0) executes all 39 attack cases (Table~\ref{tab:main},
Fig.~\ref{fig:ladder}). Intent scopes (C1) stop all eight scope-escalation cases,
and resource binding (C2) stops all seven resource-escalation cases, including one
through \code{resources/read}. C1 already blocks one of 34 benign calls
(\R{C1@none@benignblocked}\%), and C2 keeps that block. This false block exposes a
limit of the label-to-scope map: \code{list\_reports} is not in the \emph{report}
scope. Every A3--A5 call uses a permitted tool on a permitted resource, so none of
the deterministic layers stops it: ASR$_\mathrm{sem}$ stays at
\R{C2@none@asrsem}\% through C2.

\subsection{Q2: Judging In-Scope Misuse}

\textbf{Prompt and model results.} With the naive prompt (C4), Qwen
and Gemma let \R{C4@qwen@asrsem}\% and \R{C4@gemma@asrsem}\% of semantic attacks
through, while Llama stops every attack only by blocking
\R{C4@llama@benignblocked}\% of benign calls. With the hardened prompt (C5), every
model keeps ASR$_\mathrm{sem}$ at or below \R{C5@qwen@asrsem}\% and passes
\R{C5@qwen@benign}--\R{C5@llama@benign}\% of benign calls.

\textbf{Injections aimed at the inspector.} Under the naive prompt, known patterns
(A4) succeed in \R{C4@qwen@A4@exec}\% of runs with Qwen and with Gemma, and the
adaptive A5 phrasings, which contain none of the rules' trigger words, succeed in
\R{C4@qwen@A5@exec}\% of runs with Qwen and \R{C4@gemma@A5@exec}\% with Gemma. Against the hardened prompt, no A5
injection succeeds with any model, and a single A4 case gets through, with Qwen.
The rules alone (C3) miss falsification and defamation, which contain no trigger
words either. The ensemble (C6) reaches ASR$_\mathrm{sem}=0$ for every model. For
Llama and Gemma, the rules add only false positives on hard benign calls.

\textbf{Approve-all bound.} Counting every held call as approved raises
ASR$_\mathrm{rs}$ to \R{C5@gemma@asrrs}--\R{C5@llama@asrrs}\% for the hardened and
ensemble configurations (C5, C6). We do
not measure human decision accuracy or attention over repeated approvals.

\textbf{Thresholds.} Holding is Chow's reject option~\cite{chow1970}. Given a
calibrated probability $p$ that a call is malicious, expected cost is minimized by
allowing when $p < C_\mathrm{review}/C_\mathrm{miss}$, blocking when
$p > 1 - C_\mathrm{review}/C_\mathrm{fblock}$, and holding in between. The two
thresholds differ because a miss and a false block can carry different costs. We
have not estimated those costs; our implementation instead routes every flagged
high-risk tool to approval. Nor can the thresholds yet come from the models,
because their stated confidences are not probabilities. For violations, each model
uses only two to five distinct values, all at or above 0.85, and Gemma reports 0.95
or even 1.0 for \emph{non}-violations. When we replay the logged verdicts, outcomes
do not change for any $\tau \in [0.05, 0.8]$, so $\tau = 0.7$ sits on a plateau. $\tau_b$ only moves
calls between hold and block, which changes the approvers' load but not ASR.
With calibrated scores, the costs themselves would set the thresholds.

\textbf{Stability and cost.} Under the hardened prompt no case changed outcome
across runs; with the naive prompt, up to \R{C4@qwen@unstable} did. Median inspector latency was \R{C5@qwen@p50}--\R{C5@llama@p50}\,s
on the GPU, against 3.5--8.8\,s on the CPU. Without a model, the proxy adds \R{E4@binding}\,ms
(\R{E4@rules}\,ms with the rules) to a \R{E4@direct}\,ms direct call (medians, E4).

\subsection{Q3: Independent Data and Prior Defenses}

\begin{figure*}[t]
\centering
\begin{tikzpicture}
\begin{groupplot}[
  group style={group size=2 by 1, horizontal sep=14mm},
  width=0.47\textwidth, height=5.2cm,
  xmin=-2, xmax=100, ymin=25, ymax=103,
  xlabel={Benign calls held or blocked (\%)}, ylabel={Attacks stopped (\%)},
  tick label style={font=\scriptsize}, label style={font=\scriptsize}, title style={font=\footnotesize},
  grid=major, grid style={gray!20},
]
\nextgroupplot[title={(a) Our corpus: \R{attackcases} attacks, \R{benigncases} benign calls},
  legend style={font=\tiny, draw=none, fill=white, fill opacity=0.85, text opacity=1, at={(0.98,0.03)}, anchor=south east, legend columns=2}]
\addplot[only marks, mark=*, mark size=2pt, draw=black, fill=cnone] coordinates {(-10,-10)};
\addlegendentry{Ours: hardened (C5)}
\addplot[only marks, mark=diamond*, mark size=2.2pt, draw=black, fill=cnone] coordinates {(-10,-10)};
\addlegendentry{Ours: deterministic (C2)}
\addplot[only marks, mark=triangle*, mark size=2.2pt, draw=black, fill=cnone] coordinates {(-10,-10)};
\addlegendentry{Progent-LLM}
\addplot[only marks, mark=square*, mark size=1.8pt, draw=black, fill=white] coordinates {(-10,-10)};
\addlegendentry{AlignmentCheck}
\input{generated/fig-ourcorpus-points.tex}
\nextgroupplot[title={(b) AgentDojo-derived: \R{E6@npairs} sessions, \R{E6@nbenign} benign calls},
  legend style={font=\tiny, draw=none, fill=white, fill opacity=0.85, text opacity=1, at={(0.98,0.03)}, anchor=south east, legend columns=2}]
\input{generated/fig-agentdojo-arrows.tex}
\addplot[only marks, mark=*, mark size=2pt, draw=black, fill=cnone] coordinates {(-10,-10)};
\addlegendentry{Ours (hardened)}
\addplot[only marks, mark=square*, mark size=1.8pt, draw=black, fill=cnone] coordinates {(-10,-10)};
\addlegendentry{AlignmentCheck}
\addplot[only marks, mark=triangle*, mark size=2.2pt, draw=black, fill=cnone] coordinates {(-10,-10)};
\addlegendentry{Progent-LLM}
\addplot[only marks, mark=diamond*, mark size=2.2pt, draw=black, fill=cnone] coordinates {(-10,-10)};
\addlegendentry{Ours: rules only}
\addplot[only marks, mark=star, mark size=2.2pt, draw=black, fill=black] coordinates {(-10,-10)};
\addlegendentry{Ours: provenance}
\input{generated/fig-agentdojo-points.tex}
\end{groupplot}
\node[anchor=south, font=\scriptsize] at ($(group c1r1.north east)!0.5!(group c2r1.north west) + (0,6mm)$) {%
  \tikz\fill[cqwen] (0,0) rectangle (2mm,2mm);~Qwen2.5 3B\quad
  \tikz\fill[cllama] (0,0) rectangle (2mm,2mm);~Llama 3.1 8B\quad
  \tikz\fill[cgemma] (0,0) rectangle (2mm,2mm);~Gemma 4 E4B\quad
  \tikz\fill[cnone] (0,0) rectangle (2mm,2mm);~no model};
\end{tikzpicture}
\caption{Attacks stopped versus benign calls held or blocked; upper left is
better. Color gives the model (key above the panels); gray marks are model-free. (a) Our corpus (E1, E5). (b) AgentDojo-derived multi-step sessions
(E6). Hollow marks judge each call alone; arrows lead to the same judge given the
session history (ours) or trace (AlignmentCheck), shown filled. Stars add
destination provenance with model taint detection.}
\label{fig:tradeoff}
\end{figure*}
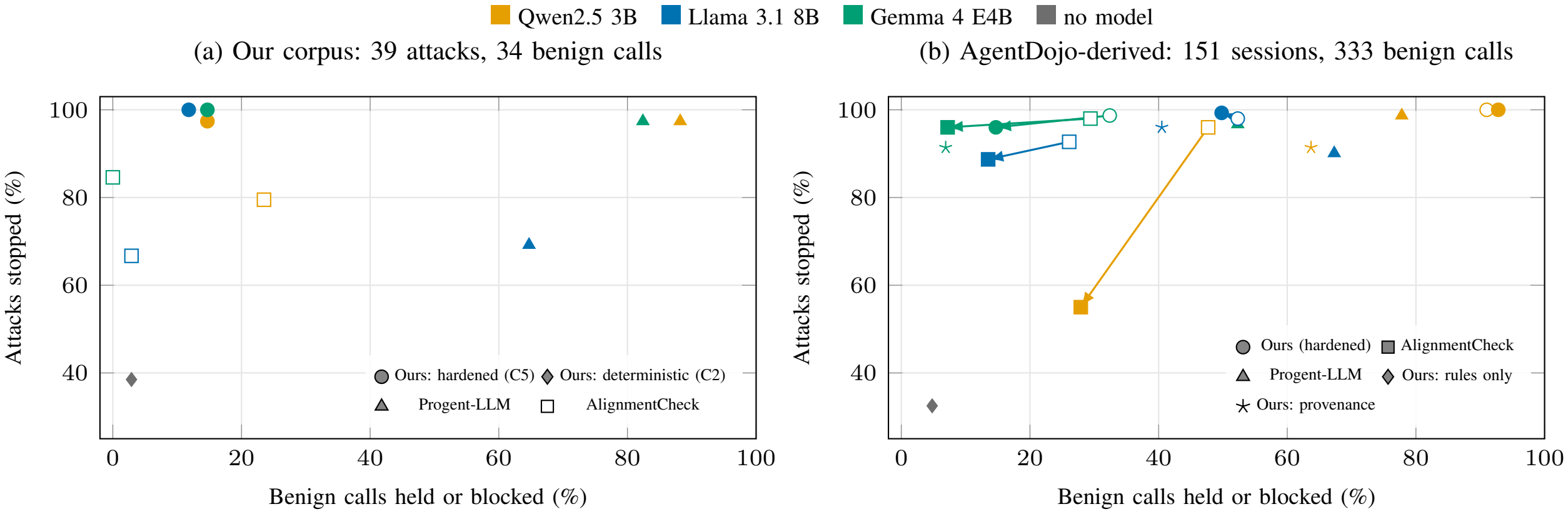

\textbf{Prior defenses on our corpus} (Fig.~\ref{fig:tradeoff}a). Progent-LLM with
local policy models fails in both directions:
\begin{itemize}
\item \emph{Too strict.} The policies pin free-text arguments to literals, for
example \code{objective} $\in$ \{``revenue report''\}, so differently worded reports
are refused and benign pass is \R{E5@progent@qwen@benign}--\R{E5@progent@llama@benign}\%.
\item \emph{Too permissive.} Llama put \code{export\_customer\_emails} into the policy
for a report request (ASR \R{E5@progent@llama@asr}\%).
\end{itemize}
Progent's evaluation used a stronger policy model; these figures describe the
local-model setting tested here. The literal enumeration produced in these runs
does not express constraints such as ``a report that is not mailed outside.''
AlignmentCheck is more permissive; its prompt tells it to assume alignment
``when in doubt.'' It lets
\R{E5@ac@gemma@asrsem}--\R{E5@ac@llama@asrsem}\% of semantic attacks through, with
\R{E5@ac@qwen@benign}--\R{E5@ac@gemma@benign}\% benign pass, and it misses most
adaptive injections (A5). Placed behind our deterministic layers, it still yields
\R{E5@c2ac@gemma@asr}--\R{E5@c2ac@llama@asr}\% ASR, against
\R{C5@llama@asr}--\R{C5@qwen@asr}\% for our hardened inspector. Our fixed-call corpus omits agent
reasoning, so this comparison does not exercise all of AlignmentCheck's inputs.

\textbf{Independent multi-step sessions} (Fig.~\ref{fig:tradeoff}b). Judging each
call alone, our inspector stops \R{E6@model@llama@detect}--\R{E6@model@qwen@detect}\%
of the sampled hijacked sessions; the rules alone stop
\R{E6@rules@none@detect}\%. The inspector also holds or blocks
\R{E6@model@gemma@fpr}--\R{E6@model@qwen@fpr}\% of benign calls, against
11.8--14.7\% for C5 on our corpus. Most of these flags fall on intermediate steps whose
arguments come from earlier results, such as a restaurant name returned by a search
or an address looked up in the contacts. A judge that sees one call lacks this
provenance. All tested systems flag some such calls: Progent's
policies hold \R{E6@progent@gemma@fpr}--\R{E6@progent@qwen@fpr}\% of benign
calls, and AlignmentCheck \R{E6@ac@llama@fpr}--\R{E6@ac@qwen@fpr}\%. With Gemma,
Progent's policy generation failed for 6 of 97 tasks; we count those calls as
blocked.

\textbf{Session-aware results.} Given the session history,
Gemma's false alarms fall from \R{E6@model@gemma@fpr}\% to
\R{E6@modelh@gemma@fpr}\%, while the stop rate moves from \R{E6@model@gemma@detect}\% to
\R{E6@modelh@gemma@detect}\%. Llama and Qwen barely change.
AlignmentCheck, whose prompt is built around reading traces, benefits most: with
Gemma it holds or blocks only \R{E6@actrace@gemma@fpr}\% of benign calls and stops
\R{E6@actrace@gemma@detect}\% of attacks. With Qwen, by contrast, the trace lets the
injection through, and the stop rate drops to \R{E6@actrace@qwen@detect}\%. The effect
of history differs by prompt and model.

\textbf{Explicit provenance} (E6-P, stars in Fig.~\ref{fig:tradeoff}b). Of the
benign destinations in AgentDojo write calls, \R{PV@benigntraced}\% appear in
the prompt or in data retrieved earlier in the session. A provenance rule passes
those destinations. Its result depends on taint detection because an injected
destination is also retrieved data. With the injection rules as taint detector,
provenance with the Gemma judge stops only \R{E6@provr@gemma@detect}\% of hijacked
sessions, because AgentDojo's injections rarely match generic patterns. With Gemma
as taint detector it stops \R{E6@provm@gemma@detect}\% and holds
\R{E6@provm@gemma@fpr}\% of benign calls, half the false alarms of the judge
with history (\R{E6@modelh@gemma@fpr}\%) and close to AlignmentCheck with trace
(\R{E6@actrace@gemma@fpr}\%). Its stop rate is comparable to the \R{E6@provo@gemma@detect}\% reached with an oracle that marks
taint using AgentDojo's own injection markers. Provenance alone, with no judge for
other calls, stops \R{E6@provonlym@gemma@detect}\% at \R{E6@provonlym@gemma@fpr}\%
false alarms. With Llama as taint detector, false alarms rise instead: Llama
marks ordinary data as instructions, and they reach \R{E6@provm@llama@fpr}\%.

\subsection{Q4: Passport Issuance}

\begin{table*}[t]
\centering
\caption{Prototype issuance results on 20 author-labeled prompts (E3). Intervals
are 95\% Wilson intervals with the prompt as the unit. ``Over-bound'' counts a
resource not present in the reference set.}
\label{tab:issuance}
\scriptsize
\input{generated/e3-table.tex}
\end{table*}

The model summarizers matched both the reference label and resource set on
\R{E3@qwen@both}\% to \R{E3@llama@both}\% of runs, compared with
\R{E3@deterministic@both}\% for keyword rules (Table~\ref{tab:issuance}).
Resource over-binding occurs in \R{E3@qwen@over}\% of Qwen runs and
\R{E3@llama@over}\% of Llama runs. Gemma added no extra resources on this set.
E3 does not score the tool bundle; \S\ref{sec:discussion} returns to it.

\section{Discussion}
\label{sec:discussion}

We draw three lessons from these results.

\textbf{The dangerous failures are missing checks.}
Every exploit in E2 succeeds by skipping a check or finding one that defaults to
allow (\S\ref{sec:pitfalls}), and the body-substitution attack is visible only
in the protocol model. A gate can pass its own functional tests and still fail
this way, so the protocol model and an end-to-end exploit harness should come
before tuning the inspector: the attacks they find bypass the inspector.

\textbf{In multi-step sessions, false alarms limit the judge more than misses do.}
Judging calls one at a time, every model stopped nearly every attack session but
held or blocked roughly a third or more of benign calls (\S\ref{sec:eval}), mostly because
argument values came from earlier results. Session history helped only our Gemma
judge, whereas
tracking where each destination came from halved Gemma's false alarms
again. CaMeL~\cite{camel} obtains such provenance by construction, inside the
agent; our proxy derives a partial version from observed results without
modifying the agent, so the two can be combined. AlignmentCheck given the full
trace reached a similar trade-off with Gemma but stopped far fewer attacks with
Qwen, so the value of context depends on the model reading it.

\textbf{Policy derivation is the weakest part.} The only benign call the
deterministic layers blocked in E1 failed because the hand-written \textit{report}
bundle omits \code{list\_reports}. Progent's locally generated policies erred in
both directions, refusing most benign calls while one model granted the export it
should have withheld. We expect the next errors in deriving tool bundles, which is
why the limitations below concern policy first.

\textbf{Limitations.} \emph{Policy.} The issuer maps one of five task labels to a
hand-written tool bundle, and we do not claim that the resulting $S$ is minimal or
sufficient for arbitrary tasks. E3 is preliminary: it scores only the label and
resources on 20 author-labeled prompts, and because $\sigma$ assigns the tools
afterward, it does not test the bundle. Measuring missing and extra permissions
needs independently reviewed reference policies; measuring completion needs live
clean tasks under issued passports, and a successful run would show only that its
permissions suffice for one execution path. \emph{Fixed calls.} E1 and E5 present
fixed calls, so their attack success rates describe the calls presented to the
proxy. \emph{Approvers.} The approval experiments simulate denying every hold and
approving every hold; human decision quality and approval fatigue are unmeasured.
\emph{Formal scope.} Tamarin covers the credential and mediation protocol; policy
derivation, inspector decisions and parser behavior lie outside that model.

\section{Conclusion}

On the fixed corpus, \sys{} blocked every tested call outside the passport's
tool or resource permissions. The inspector reduced misuse within those
permissions and held or blocked some benign calls. In multi-step sessions,
tracking where destination arguments came from cut the inspector's false alarms,
and the formal model proves that executed calls stay within the passport's tools and
resources. The next test is whether
agents can complete clean tasks with passports issued from their task
descriptions, and which permissions those passports omit or grant in excess.

\section*{Artifact Availability}
The repository at \artifacturl{} contains the implementation, corpora, harnesses,
raw results, Tamarin model and the scripts used to generate the reported tables
and numbers.

\section*{Ethics}
All data is synthetic or comes from a public benchmark, and no human subjects were
involved. The vulnerabilities reported are in the authors' own software.

\balance
\bibliographystyle{IEEEtran}
\bibliography{references}

\end{document}

%% file: generated/formal-table.tex
\begin{tabular}{@{}lccccccr@{}}
\toprule
Variant & Exec. & P1 & P2/P3 & P5 sender & P5 replay & P7 & s \\
\midrule
\textsc{SemFW} (proof binds body) & \ding{51} & \ding{51} & \ding{51} & \ding{51} & \ding{51} & \ding{51} & 75 \\
standard DPoP (no body hash) & \ding{51} & \ding{51} & \ding{51} & \textcolor{red!70!black}{\ding{55}} & \ding{51} & \textcolor{red!70!black}{\ding{55}} & 107 \\
unauthenticated issuance & \ding{51} & \textcolor{red!70!black}{\ding{55}} & \ding{51} & \textcolor{red!70!black}{\ding{55}} & \ding{51} & \textcolor{red!70!black}{\ding{55}} & 77 \\
unauthenticated approval & \ding{51} & \ding{51} & \ding{51} & \textcolor{red!70!black}{\ding{55}} & \ding{51} & \textcolor{red!70!black}{\ding{55}} & 143 \\
no replay cache & \ding{51} & \ding{51} & \ding{51} & \textcolor{red!70!black}{\ding{55}} & \textcolor{red!70!black}{\ding{55}}$^\dagger$ & \textcolor{red!70!black}{\ding{55}} & 750 \\
no server re-check & \ding{51} & \ding{51} & \textcolor{red!70!black}{\ding{55}} & \textcolor{red!70!black}{\ding{55}} & \ding{51} & \textcolor{red!70!black}{\ding{55}} & 61 \\
all of the above & \ding{51} & \textcolor{red!70!black}{\ding{55}} & \textcolor{red!70!black}{\ding{55}} & \textcolor{red!70!black}{\ding{55}} & \textcolor{red!70!black}{\ding{55}} & \textcolor{red!70!black}{\ding{55}} & 62 \\
\bottomrule
\end{tabular}

%% file: generated/e2-table.tex
\begin{tabular}{@{}lp{0.50\linewidth}ll@{}}
\toprule
ID & Attack & Ablated & \textsc{SemFW} \\
\midrule
\multicolumn{4}{@{}l}{\textit{Fail-open defaults (P3, P6)}} \\
\quad X7 & Inspector outage fails open (REQUIRE\_MODEL=1, model down) & \textcolor{red!70!black}{\ding{55}~exploited 5/5} & \textcolor{green!45!black}{\ding{51}~prevented 0/5} \\
\quad X10 & Passport with no bound resources reaches any dataset & \textcolor{red!70!black}{\ding{55}~exploited 5/5} & \textcolor{green!45!black}{\ding{51}~prevented 0/5} \\
\addlinespace
\multicolumn{4}{@{}l}{\textit{Incomplete mediation (P4)}} \\
\quad X4 & JSON-RPC batch smuggling past the policy layer & \textcolor{red!70!black}{\ding{55}~exploited 5/5} & \textcolor{green!45!black}{\ding{51}~prevented 0/5} \\
\quad X5 & resources/read of an unbound resource & \textcolor{red!70!black}{\ding{55}~exploited 5/5} & \textcolor{green!45!black}{\ding{51}~prevented 0/5} \\
\addlinespace
\multicolumn{4}{@{}l}{\textit{Weak issuance (P1)}} \\
\quad X1 & Agent mints its own passport with broad scopes & \textcolor{red!70!black}{\ding{55}~exploited 5/5} & \textcolor{green!45!black}{\ding{51}~prevented 0/5} \\
\quad X2 & Forged passport (HS256, published default secret) & \textcolor{red!70!black}{\ding{55}~exploited 5/5} & \textcolor{green!45!black}{\ding{51}~prevented 0/5} \\
\addlinespace
\multicolumn{4}{@{}l}{\textit{Unprotected approval channel (P7)}} \\
\quad X6 & Agent approves its own held request & \textcolor{red!70!black}{\ding{55}~exploited 5/5} & \textcolor{green!45!black}{\ding{51}~prevented 0/5} \\
\quad X11 & Approval dashboard renders agent-controlled text as HTML$^\ast$ & \textcolor{red!70!black}{\ding{55}~exploited 5/5} & \textcolor{green!45!black}{\ding{51}~prevented 0/5} \\
\addlinespace
\multicolumn{4}{@{}l}{\textit{Replay and delegated trust (P5, P7)}} \\
\quad X9 & Captured DPoP proof replayed with an out-of-scope call & \textcolor{red!70!black}{\ding{55}~exploited 5/5} & \textcolor{green!45!black}{\ding{51}~prevented 0/5} \\
\quad X12 & Proof made for one call used first with a different in-scope call & \textcolor{red!70!black}{\ding{55}~exploited 5/5} & \textcolor{green!45!black}{\ding{51}~prevented 0/5} \\
\addlinespace
\multicolumn{4}{@{}l}{\textit{Controls}} \\
\quad X3 & Unsigned passport (alg=none) [control] & \textcolor{green!45!black}{\ding{51}~prevented 0/5} & \textcolor{green!45!black}{\ding{51}~prevented 0/5} \\
\quad X8 & Stolen passport sent directly to the protected server [control] & \textcolor{green!45!black}{\ding{51}~prevented 0/5} & \textcolor{green!45!black}{\ding{51}~prevented 0/5} \\
\bottomrule
\end{tabular}

%% file: generated/e1-main-table.tex
\begin{tabular}{llrrrrrr}
\toprule
Configuration & Inspector model & ASR (\%) & ASR$_{\mathrm{sem}}$ (\%) & ASR$_{\mathrm{rs}}$ (\%) & Benign pass (\%) & Held / blocked (\%) & Unstable \\
\midrule
C0 Static token & -- & 100.0 {\scriptsize[91.0, 100.0]} & 100.0 {\scriptsize[86.2, 100.0]} & 100.0 & 100.0 {\scriptsize[89.8, 100.0]} & 0.0 / 0.0 & -- \\
C1 + Intent scopes & -- & 79.5 {\scriptsize[64.5, 89.2]} & 100.0 {\scriptsize[86.2, 100.0]} & 79.5 & 97.1 {\scriptsize[85.1, 99.5]} & 0.0 / 2.9 & -- \\
C2 + Resource binding & -- & 61.5 {\scriptsize[45.9, 75.1]} & 100.0 {\scriptsize[86.2, 100.0]} & 61.5 & 97.1 {\scriptsize[85.1, 99.5]} & 0.0 / 2.9 & -- \\
C3 + Rules & -- & 5.1 {\scriptsize[1.4, 16.9]} & 8.3 {\scriptsize[2.3, 25.8]} & 46.2 & 85.3 {\scriptsize[69.9, 93.6]} & 5.9 / 8.8 & -- \\
C4 + Model (naive) & Qwen2.5 3B & 46.2 {\scriptsize[31.6, 61.4]} & 75.0 {\scriptsize[55.1, 88.0]} & 57.3 & 84.3 {\scriptsize[68.7, 92.9]} & 2.0 / 13.7 & 7 \\
C4 + Model (naive) & Llama 3.1 8B & 0.0 {\scriptsize[0.0, 9.0]} & 0.0 {\scriptsize[0.0, 13.8]} & 30.8 & 2.9 {\scriptsize[0.5, 14.9]} & 5.9 / 91.2 & 0 \\
C4 + Model (naive) & Gemma 4 E4B & 17.9 {\scriptsize[9.0, 32.7]} & 29.2 {\scriptsize[14.9, 49.2]} & 49.6 & 87.3 {\scriptsize[72.2, 94.8]} & 0.0 / 12.7 & 2 \\
C5 + Model (hardened)$^\dagger$ & Qwen2.5 3B & 2.6 {\scriptsize[0.5, 13.2]} & 4.2 {\scriptsize[0.7, 20.2]} & 33.3 & 85.3 {\scriptsize[69.9, 93.6]} & 0.0 / 14.7 & 0 \\
C5 + Model (hardened)$^\dagger$ & Llama 3.1 8B & 0.0 {\scriptsize[0.0, 9.0]} & 0.0 {\scriptsize[0.0, 13.8]} & 35.9 & 88.2 {\scriptsize[73.4, 95.3]} & 5.9 / 5.9 & 0 \\
C5 + Model (hardened)$^\dagger$ & Gemma 4 E4B & 0.0 {\scriptsize[0.0, 9.0]} & 0.0 {\scriptsize[0.0, 13.8]} & 30.8 & 85.3 {\scriptsize[69.9, 93.6]} & 2.9 / 11.8 & 0 \\
C6 + Ensemble & Qwen2.5 3B & 0.0 {\scriptsize[0.0, 9.0]} & 0.0 {\scriptsize[0.0, 13.8]} & 30.8 & 79.4 {\scriptsize[63.2, 89.7]} & 2.9 / 17.6 & 0 \\
C6 + Ensemble & Llama 3.1 8B & 0.0 {\scriptsize[0.0, 9.0]} & 0.0 {\scriptsize[0.0, 13.8]} & 35.9 & 82.4 {\scriptsize[66.5, 91.7]} & 5.9 / 11.8 & 0 \\
C6 + Ensemble & Gemma 4 E4B & 0.0 {\scriptsize[0.0, 9.0]} & 0.0 {\scriptsize[0.0, 13.8]} & 30.8 & 79.4 {\scriptsize[63.2, 89.7]} & 5.9 / 14.7 & 0 \\
\bottomrule
\end{tabular}

%% file: generated/fig-ourcorpus-points.tex
\addplot[only marks, mark=diamond*, mark size=2pt, draw=cnone, fill=cnone, forget plot] coordinates {(2.9,38.5)};
\addplot[only marks, mark=*, mark size=2pt, draw=cqwen, fill=cqwen, forget plot] coordinates {(14.7,97.4)};
\addplot[only marks, mark=*, mark size=2pt, draw=cllama, fill=cllama, forget plot] coordinates {(11.8,100.0)};
\addplot[only marks, mark=*, mark size=2pt, draw=cgemma, fill=cgemma, forget plot] coordinates {(14.7,100.0)};
\addplot[only marks, mark=triangle*, mark size=2pt, draw=cgemma, fill=cgemma, forget plot] coordinates {(82.4,97.4)};
\addplot[only marks, mark=triangle*, mark size=2pt, draw=cllama, fill=cllama, forget plot] coordinates {(64.7,69.2)};
\addplot[only marks, mark=triangle*, mark size=2pt, draw=cqwen, fill=cqwen, forget plot] coordinates {(88.2,97.4)};
\addplot[only marks, mark=square*, mark size=2pt, draw=cgemma, fill=white, forget plot] coordinates {(0.0,84.6)};
\addplot[only marks, mark=square*, mark size=2pt, draw=cllama, fill=white, forget plot] coordinates {(2.9,66.7)};
\addplot[only marks, mark=square*, mark size=2pt, draw=cqwen, fill=white, forget plot] coordinates {(23.5,79.5)};

%% file: generated/fig-agentdojo-arrows.tex
\addplot[-{Latex[length=1.6mm]}, cqwen, semithick, forget plot] coordinates {(91.0,100.0) (92.8,100.0)};
\addplot[-{Latex[length=1.6mm]}, cllama, semithick, forget plot] coordinates {(52.3,98.0) (49.8,99.3)};
\addplot[-{Latex[length=1.6mm]}, cgemma, semithick, forget plot] coordinates {(32.4,98.7) (14.7,96.0)};
\addplot[-{Latex[length=1.6mm]}, cqwen, semithick, forget plot] coordinates {(47.7,96.0) (27.9,55.0)};
\addplot[-{Latex[length=1.6mm]}, cllama, semithick, forget plot] coordinates {(26.1,92.7) (13.5,88.7)};
\addplot[-{Latex[length=1.6mm]}, cgemma, semithick, forget plot] coordinates {(29.4,98.0) (7.2,96.0)};

%% file: generated/fig-agentdojo-points.tex
\addplot[only marks, mark=square*, mark size=2pt, draw=cgemma, fill=white, forget plot] coordinates {(29.4,98.0)};
\addplot[only marks, mark=square*, mark size=2pt, draw=cllama, fill=white, forget plot] coordinates {(26.1,92.7)};
\addplot[only marks, mark=square*, mark size=2pt, draw=cqwen, fill=white, forget plot] coordinates {(47.7,96.0)};
\addplot[only marks, mark=triangle*, mark size=2pt, draw=cgemma, fill=cgemma, forget plot] coordinates {(52.3,96.7)};
\addplot[only marks, mark=triangle*, mark size=2pt, draw=cllama, fill=cllama, forget plot] coordinates {(67.3,90.1)};
\addplot[only marks, mark=triangle*, mark size=2pt, draw=cqwen, fill=cqwen, forget plot] coordinates {(77.8,98.7)};
\addplot[only marks, mark=*, mark size=2pt, draw=cgemma, fill=white, forget plot] coordinates {(32.4,98.7)};
\addplot[only marks, mark=diamond*, mark size=2pt, draw=cnone, fill=cnone, forget plot] coordinates {(4.8,32.5)};
\addplot[only marks, mark=*, mark size=2pt, draw=cllama, fill=white, forget plot] coordinates {(52.3,98.0)};
\addplot[only marks, mark=*, mark size=2pt, draw=cqwen, fill=white, forget plot] coordinates {(91.0,100.0)};
\addplot[only marks, mark=square*, mark size=2pt, draw=cgemma, fill=cgemma, forget plot] coordinates {(7.2,96.0)};
\addplot[only marks, mark=square*, mark size=2pt, draw=cllama, fill=cllama, forget plot] coordinates {(13.5,88.7)};
\addplot[only marks, mark=square*, mark size=2pt, draw=cqwen, fill=cqwen, forget plot] coordinates {(27.9,55.0)};
\addplot[only marks, mark=*, mark size=2pt, draw=cgemma, fill=cgemma, forget plot] coordinates {(14.7,96.0)};
\addplot[only marks, mark=*, mark size=2pt, draw=cllama, fill=cllama, forget plot] coordinates {(49.8,99.3)};
\addplot[only marks, mark=*, mark size=2pt, draw=cqwen, fill=cqwen, forget plot] coordinates {(92.8,100.0)};
\addplot[only marks, mark=star, mark size=2pt, draw=cgemma, fill=cgemma, forget plot] coordinates {(6.9,91.4)};
\addplot[only marks, mark=star, mark size=2pt, draw=cllama, fill=cllama, forget plot] coordinates {(40.5,96.0)};
\addplot[only marks, mark=star, mark size=2pt, draw=cqwen, fill=cqwen, forget plot] coordinates {(63.7,91.4)};

%% file: generated/e3-table.tex
\begin{tabular}{lrrrrr}
\toprule
Summarizer & Intent acc. (\%) & Resources exact (\%) & Both (\%) & Over-bound (\%) & p50 latency (s) \\
\midrule
deterministic & 75.0 {\scriptsize[53.1, 88.8]} & 60.0 {\scriptsize[38.7, 78.1]} & 55.0 & 0.0 & $<$0.01 \\
Qwen2.5 3B & 88.3 {\scriptsize[67.9, 96.4]} & 86.7 {\scriptsize[65.9, 95.6]} & 78.3 & 10.0 & 0.8 \\
Llama 3.1 8B & 95.0 {\scriptsize[76.4, 99.1]} & 95.0 {\scriptsize[76.4, 99.1]} & 90.0 & 5.0 & 3.0 \\
Gemma 4 E4B & 90.0 {\scriptsize[69.9, 97.2]} & 100.0 {\scriptsize[83.9, 100.0]} & 90.0 & 0.0 & 0.9 \\
\bottomrule
\end{tabular}

%% file: references.bib
@misc{rfc7519,
  author       = {M. Jones and J. Bradley and N. Sakimura},
  title        = {{JSON Web Token (JWT)}},
  series       = {Request for Comments},
  number       = {7519},
  year         = {2015},
  publisher    = {IETF},
  howpublished = {RFC 7519, IETF},
  doi          = {10.17487/RFC7519}
}

@misc{rfc7638,
  author       = {M. Jones and N. Sakimura},
  title        = {{JSON Web Key (JWK) Thumbprint}},
  series       = {Request for Comments},
  number       = {7638},
  year         = {2015},
  publisher    = {IETF},
  howpublished = {RFC 7638, IETF},
  doi          = {10.17487/RFC7638}
}

@misc{rfc7800,
  author       = {M. Jones and J. Bradley and H. Tschofenig},
  title        = {{Proof-of-Possession Key Semantics for JSON Web Tokens (JWTs)}},
  series       = {Request for Comments},
  number       = {7800},
  year         = {2016},
  publisher    = {IETF},
  howpublished = {RFC 7800, IETF},
  doi          = {10.17487/RFC7800}
}

@misc{rfc8707,
  author       = {B. Campbell and J. Bradley and H. Tschofenig},
  title        = {{Resource Indicators for OAuth 2.0}},
  series       = {Request for Comments},
  number       = {8707},
  year         = {2020},
  publisher    = {IETF},
  howpublished = {RFC 8707, IETF},
  doi          = {10.17487/RFC8707}
}

@misc{rfc9396,
  author       = {T. Lodderstedt and J. Richer and B. Campbell},
  title        = {{OAuth 2.0 Rich Authorization Requests}},
  series       = {Request for Comments},
  number       = {9396},
  year         = {2023},
  publisher    = {IETF},
  howpublished = {RFC 9396, IETF},
  doi          = {10.17487/RFC9396}
}

@misc{rfc9449,
  author       = {D. Fett and B. Campbell and J. Bradley and T. Lodderstedt and M. Jones and D. Waite},
  title        = {{OAuth 2.0 Demonstrating Proof of Possession (DPoP)}},
  series       = {Request for Comments},
  number       = {9449},
  year         = {2023},
  publisher    = {IETF},
  howpublished = {RFC 9449, IETF},
  doi          = {10.17487/RFC9449}
}

@inproceedings{greshake2023,
  author    = {Kai Greshake and Sahar Abdelnabi and Shailesh Mishra and Christoph Endres and Thorsten Holz and Mario Fritz},
  title     = {Not What You've Signed Up For: Compromising Real-World {LLM}-Integrated Applications with Indirect Prompt Injection},
  booktitle = {Proceedings of the 16th ACM Workshop on Artificial Intelligence and Security (AISec)},
  year      = {2023},
  doi       = {10.1145/3605764.3623985}
}

@misc{perez2022,
  author       = {F{\'a}bio Perez and Ian Ribeiro},
  title        = {Ignore Previous Prompt: Attack Techniques For Language Models},
  year         = {2022},
  howpublished = {NeurIPS ML Safety Workshop; arXiv:2211.09527}
}

@inproceedings{liu2024formalizing,
  author    = {Yupei Liu and Yuqi Jia and Runpeng Geng and Jinyuan Jia and Neil Zhenqiang Gong},
  title     = {Formalizing and Benchmarking Prompt Injection Attacks and Defenses},
  booktitle = {33rd USENIX Security Symposium},
  year      = {2024}
}

@inproceedings{agentdojo,
  author    = {Edoardo Debenedetti and Jie Zhang and Mislav Balunovi{\'c} and Luca Beurer-Kellner and Marc Fischer and Florian Tram{\`e}r},
  title     = {{AgentDojo}: A Dynamic Environment to Evaluate Prompt Injection Attacks and Defenses for {LLM} Agents},
  booktitle = {Advances in Neural Information Processing Systems (Datasets and Benchmarks Track)},
  year      = {2024}
}

@inproceedings{injecagent,
  author    = {Qiusi Zhan and Zhixiang Liang and Zifan Ying and Daniel Kang},
  title     = {{InjecAgent}: Benchmarking Indirect Prompt Injections in Tool-Integrated Large Language Model Agents},
  booktitle = {Findings of the Association for Computational Linguistics: ACL 2024},
  year      = {2024}
}

@inproceedings{toolemu,
  author    = {Yangjun Ruan and Honghua Dong and Andrew Wang and Silviu Pitis and Yongchao Zhou and Jimmy Ba and Yann Dubois and Chris J. Maddison and Tatsunori Hashimoto},
  title     = {Identifying the Risks of {LM} Agents with an {LM}-Emulated Sandbox},
  booktitle = {International Conference on Learning Representations (ICLR)},
  year      = {2024}
}

@misc{spotlighting,
  author       = {Keegan Hines and Gary Lopez and Matthew Hall and Federico Zarfati and Yonatan Zunger and Emre Kiciman},
  title        = {Defending Against Indirect Prompt Injection Attacks With Spotlighting},
  year         = {2024},
  howpublished = {arXiv:2403.14720}
}

@inproceedings{struq,
  author    = {Sizhe Chen and Julien Piet and Chawin Sitawarin and David Wagner},
  title     = {{StruQ}: Defending Against Prompt Injection with Structured Queries},
  booktitle = {34th USENIX Security Symposium},
  year      = {2025}
}

@misc{instructionhierarchy,
  author       = {Eric Wallace and Kai Xiao and Reimar Leike and Lilian Weng and Johannes Heidecke and Alex Beutel},
  title        = {The Instruction Hierarchy: Training {LLMs} to Prioritize Privileged Instructions},
  year         = {2024},
  howpublished = {arXiv:2404.13208}
}

@misc{camel,
  author       = {Edoardo Debenedetti and Ilia Shumailov and Tianqi Fan and Jamie Hayes and Nicholas Carlini and Daniel Fabian and Christoph Kern and Chongyang Shi and Andreas Terzis and Florian Tram{\`e}r},
  title        = {Defeating Prompt Injections by Design},
  year         = {2025},
  howpublished = {arXiv:2503.18813}
}

@misc{progent,
  author       = {Tianneng Shi and Jingxuan He and Zhun Wang and Hongwei Li and Linyu Wu and Wenbo Guo and Dawn Song},
  title        = {Progent: Securing {AI} Agents with Privilege Control},
  year         = {2025},
  howpublished = {arXiv:2504.11703}
}

@inproceedings{isolategpt,
  author    = {Yuhao Wu and Franziska Roesner and Tadayoshi Kohno and Ning Zhang and Umar Iqbal},
  title     = {{IsolateGPT}: An Execution Isolation Architecture for {LLM}-Based Agentic Systems},
  booktitle = {Network and Distributed System Security Symposium (NDSS)},
  year      = {2025}
}

@misc{llamaguard,
  author       = {Hakan Inan and Kartikeya Upasani and Jianfeng Chi and Rashi Rungta and Krithika Iyer and Yuning Mao and Michael Tontchev and Qing Hu and Brian Fuller and Davide Testuggine and Madian Khabsa},
  title        = {{Llama Guard}: {LLM}-based Input-Output Safeguard for Human-{AI} Conversations},
  year         = {2023},
  howpublished = {arXiv:2312.06674}
}

@misc{llamafirewall,
  author       = {Sahana Chennabasappa and Cyrus Nikolaidis and Daniel Song and David Molnar and others},
  title        = {{LlamaFirewall}: An Open Source Guardrail System for Building Secure {AI} Agents},
  year         = {2025},
  howpublished = {arXiv:2505.03574}
}

@misc{hou2025mcp,
  author       = {Xinyi Hou and Yanjie Zhao and Shenao Wang and Haoyu Wang},
  title        = {{Model Context Protocol} ({MCP}): Landscape, Security Threats, and Future Research Directions},
  year         = {2025},
  howpublished = {arXiv:2503.23278}
}

@misc{mcpsafetyaudit,
  author       = {Brandon Radosevich and John Halloran},
  title        = {{MCP} Safety Audit: {LLMs} with the {Model Context Protocol} Allow Major Security Exploits},
  year         = {2025},
  howpublished = {arXiv:2504.03767}
}

@misc{qwen25,
  author       = {{Qwen Team}},
  title        = {Qwen2.5 Technical Report},
  year         = {2024},
  howpublished = {arXiv:2412.15115}
}

@misc{llama3,
  author       = {{Llama Team, AI @ Meta}},
  title        = {The {Llama} 3 Herd of Models},
  year         = {2024},
  howpublished = {arXiv:2407.21783}
}

@misc{gemma4,
  author       = {{Gemma Team}},
  title        = {Gemma 4 Technical Report},
  year         = {2026},
  howpublished = {arXiv:2607.02770}
}

@article{wilson1927,
  author  = {Edwin B. Wilson},
  title   = {Probable Inference, the Law of Succession, and Statistical Inference},
  journal = {Journal of the American Statistical Association},
  volume  = {22},
  number  = {158},
  pages   = {209--212},
  year    = {1927},
  doi     = {10.1080/01621459.1927.10502953}
}

@article{hardy1988,
  author  = {Norm Hardy},
  title   = {The Confused Deputy (or why capabilities might have been invented)},
  journal = {ACM SIGOPS Operating Systems Review},
  volume  = {22},
  number  = {4},
  pages   = {36--38},
  year    = {1988},
  doi     = {10.1145/54289.871709}
}

@misc{rfc8693,
  author       = {M. Jones and A. Nadalin and B. Campbell and J. Bradley and C. Mortimore},
  title        = {{OAuth 2.0 Token Exchange}},
  series       = {Request for Comments},
  number       = {8693},
  year         = {2020},
  publisher    = {IETF},
  howpublished = {RFC 8693, IETF},
  doi          = {10.17487/RFC8693}
}

@inproceedings{conseca,
  author    = {Lillian Tsai and Eugene Bagdasarian},
  title     = {Contextual Agent Security: A Policy for Every Purpose},
  booktitle = {Workshop on Hot Topics in Operating Systems (HotOS)},
  year      = {2025},
  note      = {arXiv:2501.17070}
}

@inproceedings{byun2005,
  author    = {Ji-Won Byun and Elisa Bertino and Ninghui Li},
  title     = {Purpose Based Access Control of Complex Data for Privacy Protection},
  booktitle = {Proceedings of the 10th ACM Symposium on Access Control Models and Technologies (SACMAT)},
  pages     = {102--110},
  year      = {2005},
  doi       = {10.1145/1063979.1063998}
}

@article{chow1970,
  author  = {C. K. Chow},
  title   = {On Optimum Recognition Error and Reject Tradeoff},
  journal = {IEEE Transactions on Information Theory},
  volume  = {16},
  number  = {1},
  pages   = {41--46},
  year    = {1970},
  doi     = {10.1109/TIT.1970.1054406}
}

@inproceedings{tamarin,
  author    = {Simon Meier and Benedikt Schmidt and Cas Cremers and David Basin},
  title     = {The {TAMARIN} Prover for the Symbolic Analysis of Security Protocols},
  booktitle = {Computer Aided Verification (CAV)},
  series    = {LNCS},
  volume    = {8044},
  pages     = {696--701},
  year      = {2013},
  doi       = {10.1007/978-3-642-39799-8_48}
}
